\pdfoutput=1
\documentclass[12pt, letterpaper]{article}
\usepackage[T1]{fontenc}

\usepackage[vmargin = 1.3in, hmargin =1.3in]{geometry}
\usepackage{setspace}
\usepackage[kerning=true,protrusion=true,expansion]{microtype}
\microtypecontext{spacing=nonfrench}

\usepackage{titlesec}

\let\originalparagraph\paragraph
\renewcommand{\paragraph}[2][.]{\originalparagraph{#2#1}} %dots after paragraph titles

\usepackage{mathtools, amsthm, amssymb, bm}
\mathtoolsset{centercolon}
\allowdisplaybreaks

\usepackage{mathrsfs}

\usepackage[caption=false]{subfig}
\usepackage{caption}

\DeclareCaptionLabelFormat{panel}{Panel #2}
\makeatletter
\renewcommand{\p@subfigure}{\thefigure.}
\makeatother

\usepackage{graphicx,tikz,xcolor}
\usetikzlibrary{arrows.meta,positioning,patterns,decorations.pathreplacing,calligraphy}
\usepackage{pgfplots, pgfplotstable}
\pgfplotsset{compat=newest}
\pgfplotsset{
	label style={font=\scriptsize},  % For xlabel/ylabel
	legend style={
		font=\footnotesize,
		nodes={font=\footnotesize}
	},
	ticklabel style={font=\scriptsize},
	axis lines=middle,
	axis line style={-latex},
	ylabel style={
		above,
		xshift=5pt,
		font=\scriptsize
	},
	xlabel style={
		below,
		xshift=-14pt,
		yshift=-10pt,
		font=\scriptsize
	},
	legend pos=north west,
	width=0.392\textwidth, scale only axis,
	samples = 100,
}
\usepgfplotslibrary{fillbetween}

\definecolor{blue}{RGB}{43,147,206}
\definecolor{GmailBlue}{RGB}{42, 93, 176}

\definecolor{red}{RGB}{221,126,0}
\definecolor{orange}{RGB}{208,106,11} 
\definecolor{green}{RGB}{0,158,115} 
\definecolor{gray}{RGB}{73, 73, 73}
\definecolor{yellow}{RGB}{230,168,0}
\definecolor{pink}{RGB}{211,0,214}

\usepackage[authoryear]{natbib}
\usepackage[
backref=page,
bookmarks=true,
bookmarksnumbered=true,
bookmarksopen=true,
pdfborder={0 0 0},
breaklinks=true,
colorlinks=true,
linkcolor=GmailBlue,
citecolor=GmailBlue,
filecolor=GmailBlue,
urlcolor=GmailBlue,
hypertexnames=false,
plainpages=false,
]{hyperref}

\hypersetup{backref=true, % Permet d'ajouter des liens dans les bibliographies
	pagebackref=true, %Ajoute un lien de retour à la page dans la bibliographie
}

\makeatletter
\newcommand\org@hypertarget{}
\let\org@hypertarget\hypertarget
\renewcommand\hypertarget[2]{%
	\Hy@raisedlink{\org@hypertarget{#1}{}}#2%
} \makeatother

\makeatletter
\renewcommand*{\NAT@spacechar}{\ }
\makeatother

\usepackage{apptools}
\AtAppendix{\counterwithin{lemma}{section}}
\AtAppendix{\counterwithin{proposition}{section}}
\AtAppendix{\counterwithin{theorem}{section}}
\AtAppendix{\counterwithin{corollary}{section}}
\AtAppendix{\counterwithin{remark}{section}}
\AtAppendix{\counterwithin{definition}{section}}

\theoremstyle{plain}
\newtheorem{theorem}{Theorem}

\newtheorem{lemma}{Lemma}
\newtheorem{corollary}{Corollary}

\newtheorem{definition}{Definition}
\newtheorem{remark}{Remark}

\let\originalleft\left
\let\originalright\right
\renewcommand{\left}{\mathopen{}\mathclose\bgroup\originalleft}
\renewcommand{\right}{\aftergroup\egroup\originalright}

\title{\bf Double votes: information aggregation and unanimity\thanks{I am indebted to Mehmet Ekmekci for continual guidance, and to Utku \"Unver and Bumin Yenmez for their advice. I am grateful for comments from Dino Gerardi, Giacomo Rubbini, Orestis Troumpounis, Federico Vaccari, and Dimitrios Xefteris. AI tools provided editorial and research assistance; all errors are mine.}}\author{\href{https://sites.google.com/view/pietrodallara12}{\color{black}{Pietro Dall'Ara}}\thanks{CSEF and University of Naples Federico II; contact: \href{mailto:pietro.dallara@gmail.com}{pietro.dallara@gmail.com}.}}

\usepackage{datetime}
\newdateformat{specialdate}{\THEDAY~\monthname[\THEMONTH] \THEYEAR}
\date{\specialdate\today}

\begin{document}
	\maketitle

\begin{abstract}
	We study information aggregation in committees that decide on a proposal by a ``double vote'': if the proposal is not adopted in a first vote, then the tally is disclosed and a second vote takes place. We characterize the voting rules that have an equilibrium implementing the full-information optimal decision. Unanimity is the only first-stage voting rule that guarantees such an equilibrium regardless of preferences, the information structure, and the second-stage voting rule.
\end{abstract}
	
	\noindent \textbf{Keywords}: Information Aggregation; Sequential Voting; Unanimity.\\
	\textbf{JEL codes}: D71, D72, D83.
	
	\newpage  \tableofcontents \normalsize \onehalfspacing \newpage

	\section{Introduction}
	Several institutions allow a proposal that fails to obtain sufficient support in a vote to be adopted in a second vote.
	For example, under Robert's Rules of Order, a committee can adopt a motion by unanimous consent; if any member objects, the committee holds a regular vote.\footnote{See: Henry M.\ Robert~III et al., \emph{Robert's Rules of Order Newly Revised}, 12th ed., New York: PublicAffairs, 2020, and \url{https://en.wikisource.org/wiki/Robert\%27s_Rules_of_Order_Revised_for_Deliberative_Assemblies/Article_8}.}
	In Spain, if a candidate for prime minister fails to obtain an absolute majority in the Congress of Deputies, the chamber votes on the same candidate two days later under a simple-majority rule.\footnote{See: \url{https://www.senado.es/web/conocersenado/normas/constitucion/detalleconstitucioncompleta/index.html?lang=en\#t4}.}
	In the US, a unionization drive leads to a representation election only if at least 30\% of employees sign authorization cards.\footnote{See: \url{https://beta.dol.gov/policy-regulations/unions-collective-bargaining/what-union/forming-union}.} Motivated by these examples, we study how the possibility of a second vote affects information aggregation.

	%Motivated by these examples, we provide a model to answer the following questions. What are the information-aggregation properties of such procedures? Can a committee aggregate more information by voting twice on a proposal than by voting once? How does the answer depend on the voting rules in the two stages? This paper studies these questions in a model of voting with common interests and private information. 
	
	%--- alternative: Can a committee aggregate more information by voting twice on a proposal than by voting once? How does the answer depend on the voting thresholds in the two stages? Motivated by these examples, this paper studies information aggregation under such procedures in a committee with common interests and private information.
	
	In the model, voters in a committee have common interests and decide whether to adopt a proposal given an unknown binary state. Every voter privately observes a binary signal about the state, and the committee decides through a \emph{double vote}: if the number of votes in favor of the proposal reaches a first threshold, then the proposal is adopted; otherwise, the tally is publicly disclosed and the committee votes again. In the second vote, the proposal is adopted if and only if the number of votes in favor reaches a second threshold. The natural benchmark is the optimal decision in case all private signals are publicly observed. This full-information decision is characterized by a \emph{full-information threshold}: the proposal is adopted if and only if the number of signals favoring adoption reaches this threshold; an equilibrium is \emph{full-information equivalent} if it implements the full-information decision for every profile of private signals. Under a \emph{single vote}, as in standard Condorcet-jury models \`a la \citet{AustenSmithBanks1996}, the committee votes once, and a full-information equivalent equilibrium exists if and only if the voting threshold equals the full-information one.

	We characterize the double votes that have a full-information equivalent
	equilibrium in symmetric strategies (Theorem~\ref{thm:FIE}). This
	equilibrium exists if and only if the first-stage threshold is at least
	the full-information threshold, or the second-stage threshold equals the full-information one.
	To see why, suppose voters vote according to their signals in stage~1, and use the disclosed tally to make the optimal decision in stage~2. The key observation is that a first-stage vote can be pivotal in \emph{two} events, because this vote both determines the policy and communicates information. First, a vote in favor can pass the proposal when a vote against would lead to rejection in stage~2. Second, a vote in favor can change the decision in stage~2 by bringing the tally up to the full-information threshold in case both votes lead to the second stage.
	If the first-stage threshold equals the full-information one, then only the first event can occur, because any tally inducing adoption in stage~2 induces adoption in stage 1. If, instead, the first-stage threshold is higher, then only the second event can occur, because a tally one vote short of the first-stage threshold leads to adoption in stage~2. In both cases, a voter is pivotal only if the other voters' favorable signals are one signal short of the full-information threshold, so voting according to the signal is optimal. Finally, if the first-stage threshold is below the full-information threshold, then any positive probability of voting to adopt in stage~1 involves the risk of suboptimal adoption. Full-information equivalence requires voters to pool against adoption in stage~1, and reduces the game to a single vote.

	As a corollary, unanimity is the only first-stage rule that guarantees the existence of a full-information equivalent equilibrium irrespective of preferences, the information structure, and the second-stage rule (Corollary \ref{cor:unanimity}). This observation contrasts with the negative properties of unanimity as a single voting rule, which is conventionally known as an ``exceptionally bad'' rule \citep{FeddersenPesendorfer1998}.

	In large committees, informative first-stage voting is compatible with asymptotic full-information equivalence, also in case full-information equivalence is not attainable. Specifically, we show that there exist equilibria in which first-stage votes convey information, second-stage votes depend on the realized tally, and the probability of implementing the full-information optimal decision converges to one (Theorem \ref{thm:large_jury}). Hence, asymptotic information aggregation does not require pooling in the first stage and relying on voting \`a la \citet{FeddersenPesendorfer1998} in the second stage.

	\paragraph{Related literature}
	We contribute to the literature on information aggregation in voting games \citep{AustenSmithBanks1996, FeddersenPesendorfer1997, Myerson1998, Wit1998, DugganMartinelli2001, KrishnaMorgan2011, KrishnaMorgan2012, EkmekciLauermann2020, barelli2022full}. The closest results are in \citet{Coughlan2000}, showing how mistrials and straw polling overturn the problems of unanimity.\footnote{See also \citet{KojimaTakagi2010}, in which \citeauthor{Coughlan2000}'s multiple-jury result is qualified.} In the straw poll studied by \citeauthor{Coughlan2000}, voters communicate before the binding vote. In our model, the first vote itself can adopt the proposal, so the first-stage threshold determines whether voters can reveal their signals without risking suboptimal decisions.\footnote{\citet{fehrler2018transparency} show theoretically and experimentally that the information-aggregation properties of straw polls depend on transparency.}
	%NunezPivato2019
	
	In a double vote, the same voters participate in both stages, so this voting mechanism relates to models of communication before voting \citep{AustenSmithFeddersen2005, AustenSmithFeddersen2006, GerardiYariv2007, VanWeelden2008, IaryczowerShiShum2018}.\footnote{\citet{MaugYilmaz2002} show that voting by two sets of voters can improve information aggregation if voters have conflicting interests. In contrast, we study the benefits of allowing the same voters to vote twice under common interests.} \citet{GerardiYariv2007} show that pre-vote deliberation makes all interior voting rules equivalent, and unanimity can restrict attainable outcomes. In contrast to the terminal voting rules in \citet{GerardiYariv2007}, the first-stage voting rules in our model differ in their ability to sustain full-information equivalence (Theorem \ref{thm:FIE}), because communication occurs through a potentially decisive vote.

	Existing work considers sequential voting. \citet{DekelPiccione2000} show that symmetric informative equilibria of simultaneous binary elections remain equilibria also if voters cast ballots sequentially; \citet{Callander2007} studies sequential voting in which voters have a preference for voting with the winner, which generates bandwagons on top of  information aggregation. \citet{Martinelli2002} and \citet{TsakasXefteris2021} study information aggregation in multi-round runoff elections with multiple alternatives. This model isolates the informational effect of repeated voting on the same proposal by restricting attention to two alternatives and pure common interests. \citet{Piketty2000} studies two consecutive elections in which voters trade off influencing the first-period outcome against communicating information through the first-period tally. In our model, both votes concern the same proposal, and the second vote occurs only if the proposal fails in the first stage.

	\section{Model}\label{sec:model}
	We study a jury model \`a la \citet{FeddersenPesendorfer1998} that includes two voting stages.
	
	\paragraph{Players, payoffs, and information}
	Let $N=\{1,\dots,n\}$, with $n\geq 2$, be a set of voters jointly choosing a policy $x\in\{A,C\}$. The set of states is $\Omega=\{G,I\}$, and the state is drawn from $\Omega$ according to a probability distribution $\mathbb P$ such that $\rho \coloneqq \mathbb{P}(G)\in(0,1)$. Voters have a common utility function $u\colon\{A,C\}\times\Omega\to\mathbb{R}$ such that: $u(C,G)>u(A,G)$ and $u(C,I)<u(A,I)$. Each voter $i\in N$ observes a signal $s_i\in S\coloneqq \{g,i\}$. Conditional on state $\omega$, signals are independently
	and identically distributed according to a probability mass function $P(\cdot | \omega)$. Letting $p_\omega\coloneqq P(g | \omega)$, we assume that  $0<p_I<p_G<1$, and define $q$ as the probability of $G$ making a voter indifferent between the two policies, $q\coloneqq (u(A,I)-u(C,I))/(u(C,G)-u(A,G)+u(A,I)-u(C,I))$.

	For every signal profile $s\in S^n$, letting $K(s)=\sum_{i\in N}\mathbb{I}(s_i=g)$, the conditional probability $\mathbb{P}(G |  s)$ depends on $s$ only through $K(s)$, and is increasing in $K(s)$. We assume that
	\begin{align}
		\mathbb{P}(G |  K(s)=0)<q< \mathbb{P}(G |  K(s)=n),
		\label{eq:nondegeneracy}
	\end{align}
	so that there exists a unique threshold $k^*\in N$ such that: $\mathbb{P}(G |  s)>q$ if and only if $K(s)\geq k^*$.

	\paragraph{Timing}
	The game has two stages and is parameterized by a pair $(\hat{k}_1,\hat{k}_2)\in N^2$ of voting thresholds. In each stage $t\in\{1,2\}$ that is reached, every voter $i$ simultaneously casts a vote $v_{it}\in V\coloneqq \{a,c\}$, having privately observed $s_i$. Let $K_t=\sum_{i\in N}\mathbb{I}(v_{it}=c)$ denote the tally in stage $t$. If $K_1\geq\hat{k}_1$, then the game terminates with policy $C$. Otherwise, the tally $K_1$, but not individual votes, is publicly disclosed, and the game proceeds to the second stage. In the second stage, each voter $i$ observes $K_1$ --- we assume perfect recall, so that voter $i$ knows $(s_i, v_{i1}, K_1)$ in the second stage. The game terminates with policy $C$ if $K_2\geq\hat{k}_2$, and with policy $A$ otherwise.

	\paragraph{Strategies and equilibrium}
	Let $H=\{(s',v,k)\in S\times V\times\{0,\dots,\hat{k}_1-1\} \mid k\geq\mathbb{I}(v=c)\} $ denote the set of second-stage private histories. A \emph{symmetric behavioral strategy profile} is a pair of functions $\mu\colon S\to[0,1]$ and $\nu\colon H\to[0,1]$, in which $\mu(s_i)$ and $\nu(s_i,v_{i1},K_1)$ are the probabilities with which voter $i$ votes $c$ in the first and second stages, respectively. Let $\mathbb{P}_{\mu,\nu}$ denote the induced probability distribution over terminal histories. An \emph{equilibrium} is a symmetric behavioral strategy profile that is part of a perfect Bayesian equilibrium (Appendix \ref{app:equilibrium}).

	\section{Full-information equivalence}

	We study voting rules that implement the decision the committee would take under full information. By \eqref{eq:nondegeneracy}, the full-information optimal decision rule $f^*\colon S^n\to\{A,C\}$ is given by $f^*(s)=C$ if $K(s)\geq k^*$ and $f^*(s)=A$ otherwise, with indifference resolved in favor of $A$.
	\begin{definition}
		An equilibrium $(\mu,\nu)$ is \emph{full-information equivalent} if, for every $s\in S^n$, we have $\mathbb{P}_{\mu,\nu}(x=f^*(s) |  s)=1$.
	\end{definition}
	
	Under a single vote, a full-information equivalent symmetric equilibrium exists if and only if the voting threshold equals $k^*$ \citep[Lemma 2]{AustenSmithBanks1996}.
	
		The following result characterizes the double votes that have a full-information equivalent equilibrium.
		
	\begin{theorem}\label{thm:FIE}
		A full-information equivalent equilibrium exists if and only if: $\hat{k}_1\geq k^*$, or $\hat{k}_2=k^*$. Moreover, if $\hat{k}_1<k^*$, then every full-information equivalent equilibrium $(\mu, \nu)$ satisfies $\mu(g)=\mu(i)=0$, $\nu(g,a,0)=1$, and $\nu(i,a,0)=0$.
	\end{theorem}
	
	Under a double vote, full-information equivalence is also attainable if the first-stage threshold is weakly higher than $k^*$, irrespective of the second-stage threshold. In particular, a double vote can implement the full-information optimal policy in two ways. If $\hat{k}_1\geq k^*$, then there exists an equilibrium in which voters vote according to their signals in the first stage, so the tally reveals all information needed to implement the right policy. The first-stage threshold ensures that policy $C$ is optimal if the game terminates in the first stage. Instead, if $\hat{k}_1<k^*$, then full-information equivalence requires that voters defer the decision to the second stage, so that $\hat{k}_2=k^*$.
	
	To see the intuition behind Theorem \ref{thm:FIE}, consider strategies in which voters vote truthfully (i.e., according to their signals) in stage~1, and cast $c$ if $K_1\geq k^*$, and $a$ otherwise, in stage 2. Because stage-2 voting is unanimous, the committee implements $C$ in stage~2 if and only if $K_1\geq k^*$. A first-stage vote can be pivotal in \emph{two} events. First, the vote can be decisive in stage~1: voting $c$ adopts $C$ immediately, whereas voting $a$ leads to a second vote that implements $A$. Second, the vote can be pivotal through communication: the game reaches stage~2 under any vote, and voting $c$ instead of $a$ moves the tally from $k^*-1$ to $k^*$. If $\hat{k}_1>k^*$, then only the second event can occur: given a number $\hat{k}_1-1$ of other votes for $c$, the committee adopts $C$ in stage~2. Instead, if $\hat{k}_1=k^*$, then only the first event can occur: $C$ is adopted in stage~1 given a number $k^*$ of $c$-votes. In both cases, if a voter is pivotal, then exactly $k^*-1$ other voters observed signal $g$, so voting truthfully is optimal.\footnote{In the proof, first-stage optimality follows from common interests \citep{McLennan1998}.} Conversely, suppose that $\hat{k}_1<k^*$. Under the first event, there are $\hat{k}_1-1$ other $c$-votes, so that $A$ is optimal for both signals, and a voter with signal $g$ wants to vote $a$. The necessity proof extends this logic to general strategies: if a type votes $c$ with positive probability, then $C$ is adopted in stage~1 with positive probability at a signal profile with at most $\hat{k}_1<k^*$ signals $g$, violating full-information equivalence. Hence, every full-information equivalent equilibrium involves pooling at $a$ in stage~1, reducing the game to a single vote in stage~2.\footnote{The pooling conclusion relies on symmetry. In asymmetric strategies, some voters can vote according to their signals in stage~1 while the rest always vote $a$. If fewer than $\hat{k}_1$ voters can vote $c$, then the first tally conveys information without inducing adoption, creating an additional case in which full-information equivalence is possible, namely $n-\hat{k}_1<\hat{k}_2<k^*$; see Appendix \ref{app:heterogeneous-interests}.}

	Theorem \ref{thm:FIE} establishes that double votes perform better than single votes in terms of information aggregation: for every single vote with threshold $\hat k_2$, adding a first vote makes full-information equivalence attainable in precisely the additional environments such that $k^*\leq\hat k_1$ and $k^*\neq\hat k_2$. As an implication, unanimity guarantees the existence of a full-information equivalent equilibrium irrespective of voters' preferences, information structure, and second-stage voting rule.
	\begin{corollary}\label{cor:unanimity}
		A full-information equivalent equilibrium exists for every value of the parameters in $(\rho,p_G,p_I,q, \hat k _2)$ if and only if $\hat{k}_1=n$.
	\end{corollary}
	
	The result extends to two other settings. First, if voters have different preferences but agree on the full-information decision at every signal profile, then unanimity remains the only first-stage rule that guarantees full-information equivalence (Appendix \ref{app:heterogeneous-interests}, in which we allow for asymmetric strategies. Second, suppose that voters observe a public signal $z$ in the second stage --- prior to the second vote --- and let $k^*(z)$ be the full-information threshold given $z$ (Appendix \ref{app:public-information}). A full-information equivalent equilibrium exists if and only if, for every realization $z$, $\hat k_1\geq k^*(z)$ --- i.e., a stage-one decision is optimal for every realization of the public signal --- or the public signal is irrelevant and  $\hat k_2$ is the full-information threshold. Appendix \ref{app:continuous-signals} extends the model to continuous signals. Given binary ballots, double votes do not allow for full-information decisions if signals are not binary. We compare the double vote with an optimal single vote; i.e., a single vote with a threshold chosen to maximize expected equilibrium utility, which corresponds to $k^*$ with binary signals. With $n\ge 3$, unanimity is the only first-stage rule that guarantees an equilibrium yielding at least the expected utility of an optimal single vote for every admissible environment and every interior second-stage rule.

	\section{Large committees}
	
	In this section, we consider a sequence of games indexed by $n$, holding fixed the remaining parameters of the model. For every $t\in\{1,2\}$, let $\hat{k}_{tn}=\lceil\hat{\gamma}_t n\rceil$, with $\hat{\gamma}_t\in(0,1)$, and let $k_n^*$ and $f_n^*$ denote the full-information threshold and optimal decision rule with $n$ voters, respectively. Finally, we define $\alpha\coloneqq\lim_{n\to\infty}k_n^*/n$, and equilibria that are responsive to the tally.\footnote{Condition \eqref{eq:nondegeneracy} holds for all sufficiently large $n$.} 
	
	\begin{definition}
		An {equilibrium} $(\mu,\nu)$ is \emph{responsive} if: $\mu(g)\neq\mu(i)$, and there exist histories $(s',v,k),\; (s',v,k')\in H$ that have positive probability under $(\mu,\nu)$ and satisfy $\nu(s',v,k)\neq\nu(s',v,k')$.
	\end{definition}

	\begin{definition}
		A sequence of equilibria $(\mu_n,\nu_n)_{n}$ is \emph{asymptotically full-information equivalent} if, for every $\omega\in\Omega$, we have
		\begin{align}
			\lim_{n\to\infty}
			\mathbb{P}_{\mu_n,\nu_n}(x=f_n^*(s) | \omega)=1.
			\label{eq:asymptotic-FIE}
		\end{align}
	\end{definition}

	\begin{theorem}\label{thm:large_jury}
		If $\hat{\gamma}_1\in(0,\alpha)$ and $\hat{\gamma}_2\in(0,1)$, then there exist an integer $\underline{n}\geq 2$ and a sequence of responsive equilibria $(\mu_n,\nu_n)_{n\geq\underline{n}}$ that is asymptotically full-information equivalent.
	\end{theorem}

	By Theorem \ref{thm:FIE}, if $\hat{\gamma}_1<\alpha$, then every full-information equivalent equilibrium involves pooling in the first stage.\footnote{Formally, this observation holds under condition \eqref{eq:nondegeneracy}.} In this case, Theorem \ref{thm:large_jury} establishes that informative first-stage voting is compatible with asymptotic full-information equivalence
	
	In the proof, we construct an equilibrium in which, in the first stage, voters with signal $g$ randomize between the two votes, and voters with signal $i$ vote $a$. Additionally, in stage~2, all voters vote $c$ if $K_1=\hat{k}_{1n}-1$, and $a$ after every lower tally. Because $2\leq\hat{k}_{2n}\leq n-1$ for large $n$, and voters vote unanimously on path in stage~2, no voter can change the second-stage decision alone. Thus, even after a unilateral deviation in stage~2, the proposal is adopted if and only if $K_1\geq\hat{k}_{1n}-1$. As in a single vote with threshold $\hat{k}_{1n}-1$ \citep{FeddersenPesendorfer1998}, voters with signal $g$ mix so that they are indifferent when exactly $\hat{k}_{1n}-2$ others vote $c$, so that the limiting share of $c$-votes is below $\hat{\gamma}_1$ in state $I$ and above it in state $G$. Therefore, conditional on state $G$, the probability that policy $C$ is implemented in the first stage converges to one, and, conditional on state $I$, the probability that the game reaches the second stage and implements policy $A$ converges to one.
	
\section{Conclusion}

Under a single vote to implement a proposal, exact information aggregation requires matching the voting threshold to the environment. Adding a second vote conditional on failure of the proposal to obtain sufficient support can change this conclusion: a sufficiently high first-stage threshold lets voters reveal their private signals. In particular, first-stage unanimity removes the need to tailor voting thresholds to preferences or the information structure. Studying costly second-stage voting or endogenous information acquisition is a natural next step, because the first-stage threshold can affect both delay and incentives to acquire information. Moreover, our analysis abstracts from career concerns and transparency over individual ballots, which can hinder information aggregation in deliberative committees \citep{fehrler2018transparency}.
	 
	 %designer who knows only the committee size can set the first threshold at unanimity and leave the final voting rule in place
	\newpage 
	\appendix

	\section{Equilibrium definition and auxiliary results}\label{app:equilibrium}

	\paragraph{Notation}
	A behavioral strategy for voter $i$ is a pair $(\mu_i,\nu_i)$ of functions $\mu_i\colon S\to[0,1]$ and $\nu_i\colon H\to[0,1]$, interpreted as in Section \ref{sec:model}. Let $\sigma=((\mu_i,\nu_i))_{i\in N}$ denote a strategy profile; we identify a symmetric strategy profile with a pair $(\mu,\nu)$ such that $(\mu_i,\nu_i)=(\mu,\nu)$ for every $i\in N$. Let $\Delta u(\omega)=u(C,\omega)-u(A,\omega)$ for every $\omega\in\Omega$, and let $v_t=(v_{it})_{i\in N}$ for every stage $t$ reached. 
	
	For every $m\in[0,1]$, let $b(\cdot;m)$ be the probability mass function on $V$ given by $b(c;m)=m$ and $b(a;m)=1-m$. Let $P(\omega,s)=\mathbb{P}(\omega)\prod_{j\in N}P(s_j | \omega)$ denote the joint probability of state $\omega$ and signal profile $s=(s_j)_{j\in N}$. The probability mass function induced by $\sigma$ on $\Omega\times S^n\times V^n$ is given, for every $(\omega,s,v_1)$, by
	\begin{align}
		P_\sigma(\omega,s,v_1)
		=
		P(\omega,s)\prod_{j\in N}
		b(v_{j1};\mu_j(s_j)).
		\label{eq:distribution}
	\end{align}
	The set of terminal histories consists of the triples $(\omega,s,v_1)$ with $K_1\geq\hat{k}_1$, each occurring with probability $P_\sigma(\omega,s,v_1)$, and the quadruples $(\omega,s,v_1,v_2)$ with $K_1<\hat{k}_1$, each occurring with probability $P_\sigma(\omega,s,v_1)\prod_{j\in N}b(v_{j2};\nu_j(s_j,v_{j1},K_1))$. Let $\mathbb{P}_\sigma$ denote the induced probability measure on terminal histories, and write $\mathbb{P}_{\mu,\nu}$ if $\sigma$ is the symmetric profile $(\mu,\nu)$. Let $\mathbb{E}$ and $\mathbb{E}_\sigma$ denote expectations with respect to $\mathbb{P}$ and $\mathbb{P}_\sigma$, respectively. A strategy profile $\sigma$ \emph{implements} a decision rule $f\colon S^n\to\{A,C\}$ if,  for every $s\in S^n$, $\mathbb{P}_\sigma(x=f(s)| s)=1$.
	
	For every $(s,v_1)\in S^n\times V^n$, let $R_\sigma(s,v_1)$ denote the probability of implementing $C$ given $(s,v_1)$: $R_\sigma(s,v_1)=1$ if $K_1\geq\hat{k}_1$ and, otherwise,
	\begin{align}
		R_\sigma(s,v_1)
		=
		\sum_{\substack{v_2\in V^n\\\sum_{j\in N}\mathbb{I}(v_{j2}=c)\geq\hat{k}_2}}
		\prod_{j\in N}
		b(v_{j2};\nu_j(s_j,v_{j1},K_1)).
		\label{eq:continuation-probability}
	\end{align}
	For every voter $i\in N$ and history $h=(s',v,k)\in H$, define $Z_i(h)=\{(\omega,s,v_1)\in\Omega\times S^n\times V^n\mid s_i=s',\; v_{i1}=v,\; K_1=k\}$.

	\paragraph{Equilibrium definition}
	A belief system $\beta=(\beta_i)_{i\in N}$ specifies, for every voter $i\in N$ and history $h\in H$, a probability mass function $\beta_i(\cdot |  h)$ on $Z_i(h)$.

	\begin{definition}
		An assessment $(\sigma,\beta)$ is a \emph{perfect Bayesian equilibrium} if the following conditions hold.
		
		\begin{enumerate}
			\item \emph{Bayesian consistency.}
			For every voter $i\in N$, history $h\in H$ such that $\sum_{z\in Z_i(h)}P_\sigma(z)>0$, and $z\in Z_i(h)$, it holds that
			\begin{align}
				\beta_i(z |  h)
				=
				\frac{P_\sigma(z)}
				{\sum_{z'\in Z_i(h)}P_\sigma(z')};
				\label{eq:bayesian-consistency}
			\end{align}
			
			\item \emph{Second-stage optimality.}
			For every voter $i\in N$, history $h\in H$, and continuation strategy $\nu_i'\colon H\to[0,1]$, letting $\sigma_i'\coloneqq (\mu_i,\nu_i')$, it holds that
			\begin{align}
				\sum_{(\omega,s,v_1)\in Z_i(h)}
				\beta_i(\omega,s,v_1 |  h)\Delta u(\omega)
				\big[
				R_\sigma(s,v_1)-R_{(\sigma_i',\sigma_{-i})}(s,v_1)
				\big]
				\geq 0;
				\label{eq:second-stage-optimality}
			\end{align}
			
			\item \emph{First-stage optimality.}
			For every voter $i\in N$, signal $s'\in S$, and strategy $\sigma_i'=(\mu_i',\nu_i')$, it holds that
			\begin{align}
				\sum_{\substack{(\omega,s,v_1)\in
						\Omega\times S^n\times V^n\\s_i=s'}}
				\Delta u(\omega)
				\big[
				P_\sigma(\omega,s,v_1)R_\sigma(s,v_1)
				-
				P_{(\sigma_i',\sigma_{-i})}(\omega,s,v_1)R_{(\sigma_i',\sigma_{-i})}(s,v_1)
				\big]
				\geq 0.
				\label{eq:first-stage-optimality}
			\end{align}
		\end{enumerate}
	\end{definition}

	\paragraph{Auxiliary results}

	\begin{remark}
		By Bayes' rule, for every $s\in S^n$,
		\begin{align}
			\frac{\mathbb{P}(G |  s)}{\mathbb{P}(I |  s)}
			=
			\frac{\rho}{1-\rho}
			\left(\frac{p_G}{p_I}\right)^{K(s)}
			\left(\frac{1-p_G}{1-p_I}\right)^{n-K(s)}.
			\label{eq:full-information-posterior}
		\end{align}
		Hence, $\mathbb{P}(G |  s)$ depends on $s$ only through
		$K(s)$ and is increasing in $K(s)$. Therefore, under condition \eqref{eq:nondegeneracy}, there exists a unique $k^*\in N$ such that, for every $s$, $\mathbb P(G|s)>q$ if and only if $K(s)\ge k^*$.
	\end{remark}
	
	\begin{lemma}\label{lem:nondegeneracy}
		There exists an integer $n_0\geq 2$ such that: if $n\geq n_0$, then condition \eqref{eq:nondegeneracy} holds.
	\end{lemma}
	\begin{proof}
		Fix $n\geq 2$ and $s\in S^n$. Because $\mathbb{P}(I| s)=1-\mathbb{P}(G| s)\in(0,1)$, condition \eqref{eq:nondegeneracy} holds if and only if
		\begin{align*}
			\frac{\mathbb{P}(G| K(s)=0)}{\mathbb{P}(I| K(s)=0)}
			<
			\frac{q}{1-q}
			<
			\frac{\mathbb{P}(G| K(s)=n)}{\mathbb{P}(I| K(s)=n)}.
		\end{align*}
		Hence, by \eqref{eq:full-information-posterior},  condition \eqref{eq:nondegeneracy} holds if and only if
		\begin{align*}
			\frac{\rho}{1-\rho}\left(\frac{1-p_G}{1-p_I}\right)^n
			<
			\frac{q}{1-q}
			<
			\frac{\rho}{1-\rho}\left(\frac{p_G}{p_I}\right)^n.
		\end{align*}
		Hence, recalling that $0<\frac{1-p_G}{1-p_I}<1<\frac{p_G}{p_I}$, there exists an integer $n_0\geq 2$ such that: if $n\geq n_0$, then \eqref{eq:nondegeneracy} holds.
	\end{proof}

	\section{Proofs}
	
	\subsection{Proof of Theorem \ref{thm:FIE}} \label{app:full-information}
	
	\begin{proof}
		\emph{Necessity.}
		Suppose that $\hat{k}_1<k^*$ and that $((\mu,\nu),\beta)$ is a full-information equivalent equilibrium. At $s=(i,\dots,i)$, we have $K(s)=0<k^*$; because $\hat{k}_1\leq n$, $K_1=n$ implies $x=C$, so full-information equivalence gives $0=\mathbb{P}_{\mu,\nu}(x=C |  s)\geq\mathbb{P}_{\mu,\nu}(K_1=n |  s)=\mu(i)^n$, and hence $\mu(i)=0$. Next, fix $s\in S^n$ with $K(s)=\hat{k}_1$. Because $K(s)<k^*$ and $\mu(i)=0$, we have $0=\mathbb{P}_{\mu,\nu}(x=C |  s)\geq\mathbb{P}_{\mu,\nu}(K_1=\hat{k}_1 |  s)=\mu(g)^{\hat{k}_1}$, and hence $\mu(g)=0$. Hence, conditional on every $s\in S^n$, with probability 1 the game reaches the second stage and $K_1=0$.
		
		Given $s=(i,\dots,i)$, full-information equivalence implies $0=\mathbb{P}_{\mu,\nu}(x=C |  s)\geq\mathbb{P}_{\mu,\nu}(K_2=n |  s)=\nu(i,a,0)^n$; similarly, given $s=(g,\dots,g)$, we have $0=\mathbb{P}_{\mu,\nu}(x=A |  s)\geq\mathbb{P}_{\mu,\nu}(K_2=0 |  s)=(1-\nu(g,a,0))^n$. Hence, $\nu(i,a,0)=0$ and $\nu(g,a,0)=1$. It follows that, for every $s$, $K_2=K(s)$ with probability one and $\mathbb{P}_{\mu,\nu}(x=C |  s)=\mathbb{I}(K(s)\geq\hat{k}_2)$. Therefore, we have $\hat{k}_2=k^*$.
		
		\emph{Sufficiency.}
		We first show that any strategy profile $\sigma$ implementing $f^*$ satisfies first-stage optimality. For every $s\in S^n$, let $D(s)=\sum_{\omega\in\Omega}P(\omega,s)\Delta u(\omega)$. By definition of $q$, $D(s)=\mathbb{P}(s)(\Delta u(G)-\Delta u(I))(\mathbb{P}(G |  s)-q)$, with $\mathbb{P}(s)>0$ and $\Delta u(G)-\Delta u(I)>0$; hence, $D(s)>0$ if $K(s)\geq k^*$ and $D(s)\leq 0$ otherwise. For every $i\in N$, $s'\in S$, and strategy $\sigma_i'$, equations \eqref{eq:distribution} and \eqref{eq:continuation-probability} imply that the terminal policy is independent of $\omega$ conditional on $s$, so the left-hand side of \eqref{eq:first-stage-optimality} equals
		\begin{align}
			\sum_{\substack{s\in S^n\\s_i=s'}}
			D(s)
			\big[
			\mathbb{I}(K(s)\geq k^*)
			-
			\mathbb{P}_{(\sigma_i',\sigma_{-i})}(x=C |  s)
			\big].
			\label{eq:FIE-first-stage-optimality}
		\end{align}
		By the sign of $D(s)$, each summand in \eqref{eq:FIE-first-stage-optimality} is nonnegative. Hence, $\sigma$ satisfies first-stage optimality.

		\medskip
		\noindent
		\emph{Case 1: $\hat{k}_1\geq k^*$.}
		Let $\mu(g)=1$, $\mu(i)=0$, and, for every $(s',v,k)\in H$,
		\begin{align}
			\nu(s',v,k)
			=
			\mathbb{I}\big(
			k-\mathbb{I}(v=c)+\mathbb{I}(s'=g)\geq k^*
			\big).
			\label{eq:separating-continuation}
		\end{align}
		For every $i\in N$ and $h=(s',v,k)\in H$, let $Z_i^*(h)=\{(\omega,s,v_1)\in Z_i(h) \mid  \mathbb{I}(v_{j1}=c)=\mathbb{I}(s_j=g)\text{ for every }j\neq i\}$, and define $\beta_i(\cdot |  h)$ on $Z_i(h)$ by
		\begin{align}
			\beta_i(\omega,s,v_1 |  h)
			=
			\frac{
				P(\omega,s)\mathbb{I}((\omega,s,v_1)\in Z_i^*(h))
			}{
				\displaystyle
				\sum_{(\omega',s'',v_1')\in Z_i^*(h)}
				P(\omega',s'')
			}.
			\label{eq:separating-beliefs}
		\end{align}
		Because $h\in H$ satisfies $0\leq k-\mathbb{I}(v=c)\leq\hat{k}_1-1\leq n-1$, the set $Z_i^*(h)$ is nonempty; because $P(\omega,s)>0$ everywhere, the denominator in \eqref{eq:separating-beliefs} is positive. Whenever $\sum_{z\in Z_i(h)}P_\sigma(z)>0$, we must have $\mathbb{I}(v=c)=\mathbb{I}(s'=g)$, so $P_\sigma(\omega,s,v_1)=P(\omega,s)\mathbb{I}((\omega,s,v_1)\in Z_i^*(h))$ on $Z_i(h)$; hence, \eqref{eq:separating-beliefs} satisfies \eqref{eq:bayesian-consistency}.
		
		To verify second-stage optimality, fix $i\in N$, $h=(s',v,k)\in H$, and $\nu_i'$, and let $\sigma_i'=(\mu,\nu_i')$. For every $(\omega,s,v_1)\in Z_i^*(h)$, we have $K(s)=k-\mathbb{I}(v=c)+\mathbb{I}(s'=g)$, so \eqref{eq:separating-continuation} gives $\nu(h)=\mathbb{I}(K(s)\geq k^*)$. Because $R_{(\sigma_i',\sigma_{-i})}(s,v_1)$ is nondecreasing in $\nu_i'(h)$, if $K(s)\geq k^*$ then $D(s)>0$ and $\nu(h)=1\geq\nu_i'(h)$, whereas if $K(s)<k^*$ then $D(s)\leq 0$ and $\nu(h)=0\leq\nu_i'(h)$. In both cases, $D(s)[R_\sigma(s,v_1)-R_{(\sigma_i',\sigma_{-i})}(s,v_1)]\geq 0$. Because membership in $Z_i^*(h)$ is independent of $\omega$, substituting \eqref{eq:separating-beliefs} into \eqref{eq:second-stage-optimality} and multiplying by its denominator gives
		\begin{align*}
			\sum_{\substack{(s,v_1)\in S^n\times V^n\\
					(G,s,v_1)\in Z_i^*(h)}}
			D(s)
			\big[
			R_\sigma(s,v_1)
			-
			R_{(\sigma_i',\sigma_{-i})}(s,v_1)
			\big]\geq 0,
		\end{align*}
		which holds because every summand is nonnegative.
		
		Finally, conditional on any $s\in S^n$, $K_1=K(s)$ with probability one. If $K(s)\geq\hat{k}_1$, then $K(s)\geq k^*$ and policy $C=f^*(s)$ is implemented in the first stage. Otherwise, every voter $j\in N$ observes $K_1=K(s)$ with $\mathbb{I}(v_{j1}=c)=\mathbb{I}(s_j=g)$, and therefore plays $\nu(s_j,v_{j1},K_1)=\mathbb{I}(K(s)\geq k^*)$; because $1\leq\hat{k}_2\leq n$, policy $C$ is implemented if $K(s)\geq k^*$ and policy $A$ otherwise. Hence, $\mathbb{P}_{\mu,\nu}(x=f^*(s) |  s)=1$ for every $s\in S^n$. First-stage optimality follows from \eqref{eq:FIE-first-stage-optimality}, so $((\mu,\nu),\beta)$ is a full-information equivalent equilibrium.
		
		\medskip
		\noindent

		\emph{Case 2: $\hat{k}_1<k^*$ and $\hat{k}_2=k^*$.}
		Let $\mu(g)=\mu(i)=0$ and $\nu(s',v,k)=\mathbb{I}(s'=g,\,k=0)$ for every $(s',v,k)\in H$. Let $\beta$ satisfy \eqref{eq:bayesian-consistency}, with arbitrary beliefs at probability-zero histories. Conditional on any $s\in S^n$, the game reaches the second stage with $K_1=0$ and $K_2=K(s)$ with probability one. Because $\hat{k}_2=k^*$, this profile implements $f^*$, and hence satisfies first-stage optimality by \eqref{eq:FIE-first-stage-optimality}.

		To verify second-stage optimality, fix $i\in N$, $h=(s',v,k)\in H$, and $\nu_i'$, and let $\sigma_i'=(\mu,\nu_i')$. If $k=0$, then $v=a$ and $h$ occurs with positive probability. By \eqref{eq:bayesian-consistency}, $\beta_i(\cdot | h)$ assigns probability $P(\omega,s)/\mathbb{P}(s_i=s')$ to $(\omega,s,(a,\dots,a))$ for every $(\omega,s)\in\Omega\times S^n$ with $s_i=s'$, and zero to all other elements of $Z_i(h)$. For every such $s$, setting $v_1=(a,\dots,a)$, we have
		\begin{align*}
			R_\sigma(s,v_1)-R_{(\sigma_i',\sigma_{-i})}(s,v_1)
			=
			\big(\mathbb{I}(s'=g)-\nu_i'(h)\big)
			\mathbb{I}\left(\sum_{j\neq i}\mathbb{I}(s_j=g)=k^*-1\right).
		\end{align*}
		Multiplying \eqref{eq:second-stage-optimality} by $\mathbb{P}(s_i=s')>0$ gives the sum over all $s\in S^n$ with $s_i=s'$ of $D(s)[R_\sigma(s,v_1)-R_{(\sigma_i',\sigma_{-i})}(s,v_1)]$. If $\sum_{j\neq i}\mathbb{I}(s_j=g)=k^*-1$, then $K(s)=k^*$ and $D(s)>0$ if $s'=g$, whereas $K(s)=k^*-1$ and $D(s)\leq 0$ if $s'=i$. In every case, each summand is nonnegative, so \eqref{eq:second-stage-optimality} holds.
		
		If $k>0$, then every voter $j\neq i$ votes $a$. Because $\hat{k}_2=k^*>\hat{k}_1\geq 1$, we have $K_2\leq 1<\hat{k}_2$, so $R_\sigma(s,v_1)=R_{(\sigma_i',\sigma_{-i})}(s,v_1)=0$ on $Z_i(h)$. Hence, \eqref{eq:second-stage-optimality} holds for every belief, and $((\mu,\nu),\beta)$ is a full-information equivalent equilibrium.
	\end{proof}
	
	\subsection{Proof of Corollary \ref{cor:unanimity}}
\begin{proof}
	If $\hat{k}_1=n$, then $\hat{k}_1\geq k^*$, so sufficiency follows from Theorem \ref{thm:FIE}. Conversely, suppose that $\hat{k}_1<n$. Fix any $\rho\in(0,1)$, any $p_I$ and $p_G$ such that $0<p_I<p_G<1$, $\hat k_2=1$, and consider a value for $q$ as follows. Because $k\mapsto\mathbb{P}(G |  K(s)=k)$ is increasing on $\{0,\dots,n\}$ and takes values in $(0,1)$, there exists $q\in(0,1)$ such that $\mathbb{P}(G |  K(s)=n-1)<q<\mathbb{P}(G |  K(s)=n)$. Because $n\geq 2$, with the given parameters (i.e., $q, \,p_I, \,p_G,\, q$) we have $\mathbb{P}(G |  K(s)=0)<\mathbb{P}(G |  K(s)=n-1)<q$, so condition \eqref{eq:nondegeneracy} holds and $k^*=n$. Because $\hat{k}_2=1$, by Theorem \ref{thm:FIE} there does not exist a full-information equivalent equilibrium.
\end{proof}

	\subsection{Proof of Theorem \ref{thm:large_jury}} \label{app:large-committees}
	\begin{proof}
		\emph{Preliminaries.}
		For every $t\in[0,1]$ and $r\in[0,1]$, define
		\begin{align*}
			L(t,r)
			=
			r\log\frac{p_G}{p_I}
			+(1-r)\log\frac{1-tp_G}{1-tp_I}.
		\end{align*}
		Because $0<p_I<p_G<1$, we have $\log(p_G/p_I)>0\geq\log((1-tp_G)/(1-tp_I))$ for all $t\in[0,1]$, so $L(t,\cdot)$ is affine and increasing on $[0,1]$. Moreover, for every $r\in[0,1)$, $L(\cdot,r)$ is continuous and decreasing on $[0,1]$.
		
		For every $t\in(0,1]$, we have $0<tp_I<tp_G<1$, which implies $L(t,tp_I) <0$, because, by strict concavity, $L(t,tp_I) <\log (tp_G+1-tp_G)$. By the same procedure, we have $-L(t,tp_G)<0$. Hence, for every $t\in(0,1]$,
		\begin{align}
			L(t,tp_I)<0<L(t,tp_G).
			\label{eq:likelihood-rate-sign}
		\end{align}
		In particular, there exists a unique $\alpha\in(p_I,p_G)$ solving $L(1,\alpha)=0$ --- i.e., $\frac{\log\frac{1-p_I}{1-p_G}}{\log\frac{p_G}{p_I}+\log\frac{1-p_I}{1-p_G}}$.
		By \eqref{eq:full-information-posterior}, $\mathbb{P}(G |  s)>q$ if and only if $L(1,K(s)/n)>\frac{1}{n}\log\frac{q(1-\rho)}{(1-q)\rho}$. By Lemma \ref{lem:nondegeneracy}, condition \eqref{eq:nondegeneracy} holds for every $n\geq n_0$, and for every such $n$ the definition of $k_n^*$ implies
		\begin{align*}
			L\left(1,\frac{k_n^*-1}{n}\right)
			\leq
			\frac{1}{n}\log\frac{q(1-\rho)}{(1-q)\rho}
			<
			L\left(1,\frac{k_n^*}{n}\right).
		\end{align*}
		Because $L(1,\cdot)$ is affine with positive slope, the outer terms differ by $O(1/n)$, so $L(1,k_n^*/n)\to 0=L(1,\alpha)$ and hence $k_n^*/n\to\alpha$.

		\emph{Equilibrium.}
		Let $\ell_n=\hat{k}_{1n}-1$. Because $\hat{\gamma}_1\in(0,\alpha)$, $\hat{\gamma}_2\in(0,1)$, and $\ell_n/n\to\hat{\gamma}_1$, we have $\lim_{n\to\infty}L(0,\ell_n/n)=L(0,\hat{\gamma}_1)>0$ and $\lim_{n\to\infty}L(1,\ell_n/n)=L(1,\hat{\gamma}_1)<L(1,\alpha)=0$, while $\frac{1}{n}\log\frac{q(1-\rho)}{(1-q)\rho}\to 0$. Hence, there exists an integer $\underline{n}\geq 2$ such that, for every $n\geq\underline{n}$, condition \eqref{eq:nondegeneracy} holds, $1\leq\ell_n\leq n-1$, $2\leq\hat{k}_{2n}\leq n-1$, and
		\begin{align}
			L\left(1,\frac{\ell_n}{n}\right)
			<
			\frac{1}{n}\log\frac{q(1-\rho)}{(1-q)\rho}
			<
			L\left(0,\frac{\ell_n}{n}\right).
			\label{eq:large-jury-bracket}
		\end{align}
		Fix any $n\geq\underline{n}$.
		
		For any $t\in(0,1)$, let $\sigma_n=(\mu_n,\nu_n)$ denote the symmetric strategy profile given by $\mu_n(g)=t$, $\mu_n(i)=0$, and $\nu_n(s',v,k)=\mathbb{I}(k=\ell_n)$ for every $(s',v,k)\in H$, and let $\beta_n$ satisfy \eqref{eq:bayesian-consistency}, with arbitrary beliefs at probability-zero histories. Fix $i\in N$, $h=(s',v,k)\in H$, and $\nu_i'$. If $k=\ell_n$, then every voter $j\neq i$ votes $c$, so $K_2\geq n-1\geq\hat{k}_{2n}$ and $R_{\sigma_n}(s,v_1)=R_{((\mu_n,\nu_i'),\sigma_{n,-i})}(s,v_1)=1$ on $Z_i(h)$; if $k<\ell_n$, then every voter $j\neq i$ votes $a$, so $K_2\leq 1<\hat{k}_{2n}$ and $R_{\sigma_n}(s,v_1)=R_{((\mu_n,\nu_i'),\sigma_{n,-i})}(s,v_1)=0$ on $Z_i(h)$. Hence, \eqref{eq:second-stage-optimality} holds for any beliefs.
		
		Let $M_i=\sum_{j\neq i}\mathbb{I}(v_{j1}=c)$. The same observation implies that, for every $(s,v_1)$ and every alternative strategy $\sigma_i'=(\mu_i',\nu_i')$, we have $R_{(\sigma_i',\sigma_{n,-i})}(s,v_1)=\mathbb{I}(K_1\geq\ell_n)=\mathbb{I}(M_i\geq\ell_n)+\mathbb{I}(v_{i1}=c)\mathbb{I}(M_i=\ell_n-1)$. Because signals are i.i.d.\ conditional on $\omega$, the pairs $(s_j,v_{j1})_{j\in N}$ are i.i.d.\ conditional on $\omega$, with $\mathbb{P}_{\sigma_n}(v_{j1}=c | \omega)=p_\omega\mu_n(g)+(1-p_\omega)\mu_n(i)=tp_\omega$. Hence, conditional on $\omega$, $M_i$ is independent of $s_i$ and binomially distributed with parameters $n-1$ and $tp_\omega$, so for every $s'\in S$ and $\omega\in\Omega$,
		\begin{align*}
			\mathbb{P}_{\sigma_n}(s_i=s',M_i=\ell_n-1 | \omega)
			=
			P(s' | \omega)\binom{n-1}{\ell_n-1}(tp_\omega)^{\ell_n-1}(1-tp_\omega)^{n-\ell_n}.
		\end{align*}
		Because $0\leq\ell_n-1\leq n-2$, $t\in(0,1)$, and $0<p_I<p_G<1$, the event $\{s_i=s',M_i=\ell_n-1\}$ occurs with positive probability. Summing over $s_{-i}$ and $v_1$ in \eqref{eq:first-stage-optimality}, its left-hand side equals
		\begin{align}
			(\mu_n(s')-\mu_i'(s'))\,\mathbb{P}_{\sigma_n}(s_i=s',M_i=\ell_n-1)(\Delta u(G)-\Delta u(I))\big(\mathbb{P}_{\sigma_n}(G |  s_i=s',M_i=\ell_n-1)-q\big).
			\label{eq:large-jury-first-stage}
		\end{align}
		By Bayes' rule,
		\begin{align*}
			\frac{\mathbb{P}_{\sigma_n}(G |  s_i=g,M_i=\ell_n-1)}{\mathbb{P}_{\sigma_n}(I |  s_i=g,M_i=\ell_n-1)}
			=
			\frac{\rho}{1-\rho}\left(\frac{p_G}{p_I}\right)^{\ell_n}\left(\frac{1-tp_G}{1-tp_I}\right)^{n-\ell_n}.
		\end{align*}
		Hence, $\mathbb{P}_{\sigma_n}(G |  s_i=g,M_i=\ell_n-1)=q$ if and only if
		\begin{align}
			L\left(t,\frac{\ell_n}{n}\right)
			=
			\frac{1}{n}\log\frac{q(1-\rho)}{(1-q)\rho}.
			\label{eq:large-jury-indifference}
		\end{align}
		By \eqref{eq:large-jury-bracket} and the continuity
		and strict monotonicity of $L(\cdot,\ell_n/n)$,
		\eqref{eq:large-jury-indifference} has a unique
		solution $t_n\in(0,1)$.
		
		Setting $t=t_n$ in $\sigma_n$, expression \eqref{eq:large-jury-first-stage} vanishes for $s'=g$ and every $\sigma_i'$. Moreover, by Bayes' rule,
		\begin{align*}
			\frac{\mathbb{P}_{\sigma_n}(G |  s_i=i,M_i=\ell_n-1)}{\mathbb{P}_{\sigma_n}(I |  s_i=i,M_i=\ell_n-1)}
			& =
			\frac{p_I(1-p_G)}{p_G(1-p_I)}\frac{q}{1-q}\\
			&
			<
			\frac{q}{1-q},
		\end{align*}
		so $\mathbb{P}_{\sigma_n}(G |  s_i=i,M_i=\ell_n-1)<q$. Because $\mu_n(i)=0\leq\mu_i'(i)$, expression \eqref{eq:large-jury-first-stage} is nonnegative for $s'=i$ and every $\sigma_i'$. Hence, \eqref{eq:first-stage-optimality} holds, and $(\sigma_n,\beta_n)$ is an equilibrium.
		
		\emph{Information aggregation.}
		By continuity and strict monotonicity,
		$L(\cdot,\hat{\gamma}_1)$ has a unique zero
		$t^*\in(0,1)$.
		By compactness of $[0,1]$, continuity of $L$, and
		\eqref{eq:large-jury-indifference}, $t_n\to t^*$. By \eqref{eq:likelihood-rate-sign}, $L(t^*,t^*p_I)<0=L(t^*,\hat{\gamma}_1)<L(t^*,t^*p_G)$, and strict monotonicity of $L(t^*,\cdot)$ gives $t^*p_I<\hat{\gamma}_1<t^*p_G$.
		
		Fix $\varepsilon=\frac{1}{2}\min\{t^*p_G-\hat{\gamma}_1,\,\hat{\gamma}_1-t^*p_I\}>0$. Because $t_n\to t^*$ and $\ell_n/n\to\hat{\gamma}_1$, for all sufficiently large $n$ we have $t_np_I+\varepsilon<\ell_n/n<t_np_G-\varepsilon$, so $\{K_1<\ell_n\}\subseteq\{|K_1/n-t_np_G|\geq\varepsilon\}$ and $\{K_1\geq\ell_n\}\subseteq\{|K_1/n-t_np_I|\geq\varepsilon\}$. Under $\sigma_n$, conditional on $\omega$, $K_1$ is binomially distributed with parameters $n$ and $t_np_\omega$, so Chebyshev's inequality gives
		$ \mathbb{P}_{\sigma_n}\left( |\frac{K_1}{n}-t_np_\omega |\geq\varepsilon |  \omega\right)
			\leq
			\frac{t_np_\omega(1-t_np_\omega)}{n\varepsilon^2}$, which implies 
			$	\mathbb{P}_{\sigma_n}\left( |\frac{K_1}{n}-t_np_\omega |\geq\varepsilon | \omega\right)
			\leq \frac{1}{4n\varepsilon^2}$.
		Because policy $C$ is implemented under $\sigma_n$ if and only if $K_1\geq\ell_n$, it follows that $\lim_{n\to\infty}\mathbb{P}_{\sigma_n}(x=C |  G)=\lim_{n\to\infty}\mathbb{P}_{\sigma_n}(x=A |  I)=1$. Moreover, because $p_I<\alpha<p_G$ and $k_n^*/n\to\alpha$, the weak law of large numbers implies $\lim_{n\to\infty}\mathbb{P}(f_n^*(s)=C |  G)=\lim_{n\to\infty}\mathbb{P}(f_n^*(s)=A |  I)=1$. Because $\mathbb{P}_{\sigma_n}(x\neq f_n^*(s) |  G)\leq\mathbb{P}_{\sigma_n}(x\neq C |  G)+\mathbb{P}(f_n^*(s)\neq C |  G)$ and $\mathbb{P}_{\sigma_n}(x\neq f_n^*(s) |  I)\leq\mathbb{P}_{\sigma_n}(x\neq A |  I)+\mathbb{P}(f_n^*(s)\neq A |  I)$, condition \eqref{eq:asymptotic-FIE} holds.
		
		\emph{Responsiveness.}
		Because $t_n\in(0,1)$, we have $\mu_n(g)=t_n\neq 0=\mu_n(i)$. Moreover, because $\mu_n(i)=0$, if $s_i=i$, then $v_{i1}=a$ with probability one and $K_1=M_i$. Because $p_\omega<1$, $0<t_np_\omega<1$, and $1\leq\ell_n\leq n-1$, the binomial variable $M_i$ has full support on $\{0,\dots,n-1\}$ conditional on $\omega$, so both $(i,a,0)$ and $(i,a,\ell_n)$ belong to $H$ and occur with positive probability. Because $\nu_n(i,a,0)=0<1=\nu_n(i,a,\ell_n)$, the equilibrium $(\mu_n,\nu_n)$ is responsive.
	\end{proof}

	\section{Supplemental appendix}
\subsection{Heterogeneous interests}\label{app:heterogeneous-interests}
In this appendix, we extend Theorem \ref{thm:FIE} and Corollary \ref{cor:unanimity} to the case of small heterogeneity in cutoffs, via Theorem \ref{thm:FIE-heterogeneous} and Corollary \ref{cor:unanimity-heterogeneous}, respectively.

Throughout this subsection, we consider the model in the main text and Appendix \ref{app:equilibrium}, except that each voter $j\in N$ has utility function $u_j$. Let $\Delta u_j(\omega)=u_j(C,\omega)-u_j(A,\omega)$, such that $\Delta u_j(G)>0>\Delta u_j(I)$, and let $
	q_j\coloneqq
	\frac{-\Delta u_j(I)}
	{\Delta u_j(G)-\Delta u_j(I)}$.
Let $\pi_k\coloneqq\mathbb{P}(G |  K(s)=k)$, and let $q_{(1)}\leq\cdots\leq q_{(n)}$ be the ordered cutoffs. Under full information, voter $j$ votes $c$ if and only if $\pi_{K(s)}>q_j$. Hence, under the voting threshold $\hat{k}_2$, the full-information decision is $C$ if and only if $\pi_{K(s)}>q_{(\hat{k}_2)}$.

Assume that $\pi_0<q_{(\hat{k}_2)}<\pi_n$, and let $k^*\coloneqq\min\{k\in N\mid \pi_k>q_{(\hat{k}_2)}\}$. We further assume that
\begin{align}
	\pi_{k^*-1}\leq q_{(1)}
	\leq q_{(n)}<\pi_{k^*}.
	\label{eq:heterogeneous-agreement}
\end{align}
Then every voter weakly prefers $A$ if $K(s)<k^*$ and strictly prefers $C$ if $K(s)\geq k^*$. Hence, the full-information decision rule is $f^*(s)=C$ if $K(s)\geq k^*$ and $f^*(s)=A$ otherwise. A strategy profile $\sigma=((\mu_j,\nu_j))_{j\in N}$ is an equilibrium if it is part of a perfect Bayesian equilibrium as defined in Appendix \ref{app:equilibrium}, with $\Delta u_j$ in voter $j$'s optimality conditions, and is full-information equivalent if, for every $s\in S^n$, we have $\mathbb{P}_\sigma(x=f^*(s) |  s)=1$.

\begin{theorem}\label{thm:FIE-heterogeneous}
	A full-information equivalent equilibrium exists if and only if: $\hat{k}_1\geq k^*$, or $\hat{k}_2=k^*$, or $n-\hat{k}_1<\hat{k}_2<k^*$.
\end{theorem}

\begin{proof}
	\emph{Necessity.}
	Suppose that $\hat{k}_1<k^*$ and that $\sigma=((\mu_j,\nu_j))_{j\in N}$ is a full-information equivalent equilibrium. Let $D=\{j\in N\mid \max_{s'\in S}\mu_j(s')>0\}$ and $m=|D|$. If $m\geq\hat{k}_1$, then choose $\hat{k}_1$ voters in $D$, assign to each chosen voter a signal $s_j\in S$ such that $\mu_j(s_j)>0$, and assign signal $i$ to every other voter. At this profile $s$, we have $K(s)\leq\hat{k}_1<k^*$, so $f^*(s)=A$. Because voters randomize independently, all chosen voters cast $c$ with positive probability, implementing $C$ and contradicting full-information equivalence. Hence $m<\hat{k}_1$, and the first vote fails with probability one for every $s\in S^n$.
	
	For every voter $j\in N$, select a ballot in the support of $b(\cdot;\mu_j(s_j))$ for every $s_j\in S$ and a ballot in the support of $b(\cdot;\nu_j(h))$ for every $h\in H$. Conditional on every $s\in S^n$, the resulting ballot path has positive probability under $\sigma$, so the selected pure strategies also implement $f^*$. Fix $r\in\{0,\dots,m\}$ with $1\leq k^*-r\leq n-m$ and a signal profile in $D$ containing $r$ signals $g$. Because every voter outside $D$ always casts $a$ in stage~1, both the first-stage tally and the second-stage ballots in $D$ remain fixed as the signals outside $D$ vary. Let $b$ denote the number of second-stage $c$-votes cast by voters in $D$.
	
	Fix any $j\notin D$, and assign signal $g$ to exactly $k^*-r-1$ other voters outside $D$. Changing $s_j$ from $i$ to $g$ changes $f^*(s)$ from $A$ to $C$ while leaving every other ballot fixed. Hence, at this tally, voter $j$ casts $a$ if $s_j=i$ and $c$ if $s_j=g$. Because this argument applies to every $j\notin D$, evaluating the second-stage tally at signal profiles outside $D$ with $k^*-r-1$ and $k^*-r$ signals $g$, respectively, gives
	\begin{align*}
		b+k^*-r-1<\hat{k}_2\leq b+k^*-r.
	\end{align*}
	Hence $\hat{k}_2=b+k^*-r$, with $0\leq b\leq m$. Because $m<\hat{k}_1<k^*\leq n$, both $r=m$ and $r=\max\{0,k^*-(n-m)\}$ satisfy $r\in\{0,\dots,m\}$ and $1\leq k^*-r\leq n-m$. Setting $r=m$ gives $\hat{k}_2\leq k^*$, and setting $r=\max\{0,k^*-(n-m)\}$ gives $\hat{k}_2\geq\min\{k^*,n-m\}$. Therefore, if $\hat{k}_2<k^*$, then $\hat{k}_2\geq n-m>n-\hat{k}_1$.
	
	\emph{Sufficiency.}
	For every voter $j\in N$ and every $s\in S^n$, let $D_j(s)=\sum_{\omega\in\Omega}P(\omega,s)\Delta u_j(\omega)=\mathbb{P}(s)(\Delta u_j(G)-\Delta u_j(I))(\pi_{K(s)}-q_j)$. By \eqref{eq:heterogeneous-agreement}, $D_j(s)\leq 0$ if $K(s)<k^*$ and $D_j(s)>0$ if $K(s)\geq k^*$. By the argument used for \eqref{eq:FIE-first-stage-optimality}, any strategy profile $\sigma$ implementing $f^*$ satisfies first-stage optimality \eqref{eq:first-stage-optimality} for every voter $j\in N$.

	Moreover, under any belief system $\beta$ satisfying \eqref{eq:bayesian-consistency}, first-stage optimality implies second-stage optimality \eqref{eq:second-stage-optimality} at every history $h=(s',v,k)\in H$ such that $\sum_{z\in Z_j(h)}P_\sigma(z)>0$. 	Fix any continuation strategy $\nu_j'\colon H\to[0,1]$, and define $\tilde{\sigma}_j=(\mu_j,\tilde{\nu}_j)$ to agree with $\sigma_j$ except that $\tilde{\nu}_j(h)=\nu_j'(h)$. Then the left-hand side of \eqref{eq:first-stage-optimality} for voter $j$ at signal $s'$ and deviation $\tilde{\sigma}_j$ equals $\sum_{(\omega,s,v_1)\in Z_j(h)}P_\sigma(\omega,s,v_1)\Delta u_j(\omega)[R_\sigma(s,v_1)-R_{((\mu_j,\nu_j'),\sigma_{-j})}(s,v_1)]$. Dividing by $\sum_{z\in Z_j(h)}P_\sigma(z)>0$ and applying \eqref{eq:bayesian-consistency} gives \eqref{eq:second-stage-optimality}.
	
	In each construction below, we specify strategies on positive-probability histories so that $f^*$ is implemented, and we define $\beta$ on such histories by \eqref{eq:bayesian-consistency}. At each remaining private history $h=(s',v,k)\in H$, we set $\nu_j(h)=0$. Because $h\in H$ satisfies $0\leq k-\mathbb{I}(v=c)\leq\hat{k}_1-1\leq n-1$, there exists a node $(I,s,v_1)\in Z_j(h)$. We assign $\beta_j(I,s,v_1 |  h)=1$. Because $R_{((\mu_j,\nu_j'),\sigma_{-j})}(s,v_1)$ is nondecreasing in $\nu_j'(h)$, $\nu_j(h)=0\leq\nu_j'(h)$, and $\Delta u_j(I)<0$, condition \eqref{eq:second-stage-optimality} holds at $h$.
	
	If $\hat{k}_1\geq k^*$, then let every voter cast $c$ in stage~1 if and only if $s_j=g$, and cast $c$ in stage~2 if and only if $K_1\geq k^*$. Then $K_1=K(s)$, so policy $f^*(s)$ is implemented. If $\hat{k}_2=k^*$, then let every voter cast $a$ in stage~1 and cast $c$ in stage~2 if and only if $s_j=g$. Then $K_1=0$ and $K_2=K(s)$, so policy $f^*(s)$ is implemented.
	
	Finally, suppose that $n-\hat{k}_1<\hat{k}_2<k^*$, and set $m=n-\hat{k}_2$. In stage~1, let $\mu_j(s')=\mathbb{I}(j\leq m,\,s'=g)$ for every $j\in N$ and $s'\in S$. Because $m<\hat{k}_1$, the tally $r=K_1=\sum_{j=1}^m\mathbb{I}(s_j=g)$ is always disclosed. At every positive-probability history $(s',v,r)\in H$, set
	\begin{align*}
		\nu_j(s',v,r) = \begin{cases} \mathbb{I}(j\leq r+\hat{k}_2-k^*), & \text{if} \ j\leq m,\\
			\mathbb{I}(r+\hat{k}_2\geq k^*)\mathbb I(s'=g), &\text{if} \ j>m.
			\end{cases}
	\end{align*}
	If $r+\hat{k}_2<k^*$, then $r+\hat{k}_2-k^*\leq -1$, so $K_2=0<\hat{k}_2$ and $K(s)\leq r+(n-m)=r+\hat{k}_2<k^*$, implementing $A=f^*(s)$. If $r+\hat{k}_2\geq k^*$, then $0\leq r+\hat{k}_2-k^*<r\leq m$, so $K_2=(r+\hat{k}_2-k^*)+(K(s)-r)$, which reaches $\hat{k}_2$ if and only if $K(s)\geq k^*$.
\end{proof}

\begin{remark}
	The additional case in Theorem~\ref{thm:FIE-heterogeneous} arises because we do not restrict attention to symmetric equilibria, and it occurs even with common payoffs.
	
	Let $n=3$, $\hat{k}_1=\hat{k}_2=2$, and $\pi_2<q<\pi_3$, so that $k^*=3$. By Theorem~\ref{thm:FIE}, no symmetric full-information equivalent equilibrium exists. However, there exists an equilibrium that implements the full-information decision. In stage~1, voter~1 casts $c$ if and only if $s_1=g$, and voters~2 and~3 cast $a$. Hence the first vote fails and $K_1=\mathbb{I}(s_1=g)$. In stage~2, at positive-probability histories, voter~1 casts $a$, and each $j\in\{2,3\}$ casts $c$ if and only if $K_1=1$ and $s_j=g$. Hence $C$ is adopted if and only if all three signals are $g$.
\end{remark}

\begin{corollary}\label{cor:unanimity-heterogeneous}
	A full-information equivalent equilibrium exists for every admissible value of the parameters in $(\rho, p_G, p_I, q_1, \dots, q_n, \hat{k}_2)$ if and only if $\hat{k}_1=n$.
\end{corollary}

\begin{proof}
	If $\hat{k}_1=n$, then $\hat{k}_1\geq k^*$ for every admissible parameter vector, so sufficiency follows from Theorem~\ref{thm:FIE-heterogeneous}. Conversely, fix $\hat{k}_1<n$ and any admissible $\rho$, $p_G$, and $p_I$. Choose $\hat{k}_2=1$ and distinct cutoffs $q_1,\dots,q_n\in(\pi_{n-1},\pi_n)$. Because $n\geq 2$, we have $\pi_0<\pi_{n-1}<q_{(1)}\leq q_{(n)}<\pi_n$, so $k^*=n$ and \eqref{eq:heterogeneous-agreement} holds. Because $\hat{k}_1<n=k^*$ and $\hat{k}_2=1\leq n-\hat{k}_1$, none of the three conditions in Theorem~\ref{thm:FIE-heterogeneous} holds.
\end{proof}
\subsection{Public information in the second stage}\label{app:public-information}
We retain the model of Section \ref{sec:model} and Appendix \ref{app:equilibrium}, except that a public signal $z$ with finite support $E$ is drawn after the first stage ends. Conditional on $\omega$, the public signal and the private signals are independent, and $
	\mathbb{P}(s,z |  \omega)
	=
	\ell_\omega(z)\prod_{j\in N}P(s_j |  \omega)$, 
in which $\ell_\omega(z)>0$ for every $(\omega,z)\in\Omega\times E$. For every $k\in\{0,\dots,n\}$ and $z\in E$, let $\pi_k\coloneqq\mathbb{P}(G |  K(s)=k)$ and $\pi_k(z)\coloneqq\mathbb{P}(G |  K(s)=k,z)$. We replace condition \eqref{eq:nondegeneracy} with the assumption that, for every $z\in E$,
\begin{align}
	\pi_0(z)<q<\pi_n(z).
	\label{eq:public-nondegeneracy}
\end{align}
By the law of total probability, $\pi_k=\sum_{z\in E}\mathbb{P}(z |  K(s)=k)\pi_k(z)$, so \eqref{eq:public-nondegeneracy} implies \eqref{eq:nondegeneracy}.

A symmetric behavioral strategy profile is a pair $\sigma=(\mu,\nu)$ with $\mu\colon S\to[0,1]$ and $\nu\colon H\times E\to[0,1]$. As in Appendix \ref{app:equilibrium}, any profile $\sigma=((\mu_j,\nu_j))_{j\in N}$ induces a probability measure $\mathbb{P}_\sigma$ (written $\mathbb{P}_{\mu,\nu}$ if $\sigma$ is symmetric) on terminal histories augmented by $z$, in which $z$ is drawn with probability $\ell_\omega(z)$ conditional on $(\omega,s,v_1)$ and, if $K_1<\hat{k}_1$, then each voter $j$ casts $c$ in stage~2 with probability $\nu_j(s_j,v_{j1},K_1,z)$. Let $\mathbb{E}_\sigma$ denote expectation with respect to $\mathbb{P}_\sigma$. A symmetric profile $\sigma=(\mu,\nu)$ is an equilibrium if there exist beliefs $\beta_j(\cdot |  h,z)$ on $Z_j(h)$ such that: for every $z\in E$, conditions \eqref{eq:bayesian-consistency} and \eqref{eq:second-stage-optimality} hold for $(\mu,\nu(\cdot,z))$ under the conditional prior $\mathbb{P}(G |  z)$; and, for every $j\in N$, $s'\in S$, and strategy $\sigma'_j$, $
	\mathbb{E}_\sigma[u(x,\omega) |  s_j=s']
	\geq
	\mathbb{E}_{(\sigma'_j,\sigma_{-j})}[u(x,\omega) |  s_j=s']$.

By conditional independence and \eqref{eq:full-information-posterior}, we have $\mathbb{P}(G |  s,z)=\pi_{K(s)}(z)$ and
\begin{align}
	\frac{\pi_k(z)}{1-\pi_k(z)}
	=
	\frac{\pi_k}{1-\pi_k}\frac{\ell_G(z)}{\ell_I(z)}.
	\label{eq:public-posterior}
\end{align}
By \eqref{eq:public-nondegeneracy}, for every $z\in E$, there exists a unique threshold $k^*(z)\coloneqq\min\{k\in N\mid \pi_k(z)>q\}\in N$. The full-information optimal decision rule is $f^*(s,z)=C$ if $K(s)\geq k^*(z)$ and $f^*(s,z)=A$ otherwise. An equilibrium $(\mu,\nu)$ is full-information equivalent if $\mathbb{P}_{\mu,\nu}(x=f^*(s,z) |  s,z)=1$ for every $(s,z)\in S^n\times E$.

\begin{theorem}\label{thm:FIE-public}
	A full-information equivalent equilibrium exists if and only if: $\hat{k}_1\geq\max_{z\in E}k^*(z)$, or $\hat{k}_2=k^*(z)$ for every $z\in E$.
\end{theorem}
\begin{proof}
	\emph{Necessity.}
	Let $(\mu,\nu)$ be a full-information equivalent equilibrium, and suppose that $\hat{k}_1<k^*(z')$ for some $z'\in E$. Conditional on $z'$, the first paragraph of the necessity proof in Appendix \ref{app:full-information} applies directly and gives $\mu(i)=\mu(g)=0$, because $\mu$ depends only on own signals and $(\mu,\nu)$ implements $f^*(s,z')$ for every $s\in S^n$. Because $\mu$ does not depend on $z$, for every $(s,z)\in S^n\times E$ the game reaches stage~2 with $K_1=0$ and $v_{j1}=a$ for every $j\in N$ with probability one. Fix any $z\in E$. Because $k^*(z)\in N$, applying the second paragraph of the necessity proof in Appendix \ref{app:full-information} conditional on $z$ gives $\nu(i,a,0,z)=0$, $\nu(g,a,0,z)=1$, and $\hat{k}_2=k^*(z)$. Because $z\in E$ is arbitrary, $\hat{k}_2=k^*(z)$ for every $z\in E$.
	
	\emph{Sufficiency.}
	We first specify each symmetric profile $\sigma=(\mu,\nu)$ on positive-probability histories. If $\hat{k}_1\geq\max_{z\in E}k^*(z)$, then let $\mu(g)=1$, $\mu(i)=0$, and $\nu(s',v,k,z)=\mathbb{I}(k\geq k^*(z))$ at every positive-probability history $(s',v,k,z)\in H\times E$. Conditional on every $(s,z)\in S^n\times E$, we have $K_1=K(s)$ with probability one: if $K(s)\geq\hat{k}_1$, then $K(s)\geq k^*(z)$ and $C=f^*(s,z)$ is adopted in stage~1; if $K(s)<\hat{k}_1$, then every voter casts $c$ in stage~2 if and only if $K(s)\geq k^*(z)$, implementing $f^*(s,z)$ because $1\leq\hat{k}_2\leq n$. If $\hat{k}_2=k^*(z)$ for every $z\in E$, then let $\mu(g)=\mu(i)=0$ and $\nu(s',a,0,z)=\mathbb{I}(s'=g)$ for every $s'\in S$ and $z\in E$. Then $K_1=0$ and $K_2=K(s)$ with probability one conditional on every $(s,z)\in S^n\times E$, implementing $f^*(s,z)$.
	
	Because $\mu$ is symmetric and signals are identically distributed, the set of positive-probability histories in $H\times E$ is the same for every voter. Set $\nu(h,z)=0$ at every probability-zero history $(h,z)\in H\times E$, so that $\sigma=(\mu,\nu)$ is symmetric. For every $j\in N$ and $z\in E$, define $\beta_j(\cdot |  h,z)$ by \eqref{eq:bayesian-consistency} under prior $\mathbb{P}(G |  z)$ at every positive-probability history $h\in H$. At each probability-zero history $h=(s',v,k)\in H$, because $0\leq k-\mathbb{I}(v=c)\leq n-1$, there exists a node $(I,s,v_1)\in Z_j(h)$; assign $\beta_j(I,s,v_1 |  h,z)=1$. For $(\mu,\nu(\cdot,z))$ and any continuation strategy $\nu_j'\colon H\to[0,1]$, because $\nu(h,z)=0\leq\nu_j'(h)$, the probability of implementing $C$ at $(s,v_1)$ is nondecreasing in $\nu_j'(h)$, and $\Delta u(I)<0$, condition \eqref{eq:second-stage-optimality} holds at $h$.
	
	Fix any $j\in N$, $s'\in S$, $z\in E$, and strategy $\sigma_j'$. Because $\sigma$ implements $f^*(s,z)$ with probability one conditional on every $s\in S^n$, the argument for \eqref{eq:FIE-first-stage-optimality} with prior $\mathbb{P}(G |  z)\in(0,1)$ and threshold $k^*(z)$ gives
	\begin{align*}
		\mathbb{E}_\sigma[u(x,\omega) |  s_j=s',z]
		\geq
		\mathbb{E}_{(\sigma_j',\sigma_{-j})}[u(x,\omega) |  s_j=s',z].
	\end{align*}
	Because the distribution of $z$ conditional on $s_j=s'$ does not depend on strategies, averaging over $z\in E$ conditional on $s_j=s'$ gives first-stage optimality. For every fixed $z\in E$, confining $\sigma_j'$ to a single positive-probability history $(h,z)\in H\times E$ as in the proof of Theorem \ref{thm:FIE-heterogeneous} gives \eqref{eq:second-stage-optimality} at $h$ for $(\mu,\nu(\cdot,z))$ under prior $\mathbb{P}(G |  z)$.
\end{proof}

\begin{corollary}\label{cor:unanimity-public}
	A full-information equivalent equilibrium exists for every admissible value of the parameters in $(\rho,p_G,p_I,q,\hat{k}_2)$ if and only if $\hat{k}_1=n$.
\end{corollary}

\begin{proof}
	If $\hat{k}_1=n$, then \eqref{eq:public-nondegeneracy} implies $\max_{z\in E}k^*(z)\leq n=\hat{k}_1$, so sufficiency follows from Theorem \ref{thm:FIE-public}. Conversely, fix $\hat{k}_1<n$. Let $z_-,z_+\in E$ minimize and maximize $\ell_G(z)/\ell_I(z)$ over $E$, respectively. Fix any $\rho,p_I\in(0,1)$, and choose $p_G\in(p_I,1)$ sufficiently close to one that
	\begin{align*}
		\frac{p_G(1-p_I)}{p_I(1-p_G)}
		>
		\frac{\ell_G(z_+)/\ell_I(z_+)}{\ell_G(z_-)/\ell_I(z_-)}.
	\end{align*}
	By \eqref{eq:full-information-posterior} and \eqref{eq:public-posterior}, this inequality implies $\pi_{n-1}(z_+)<\pi_n(z_-)$. Choose $q\in(\pi_{n-1}(z_+),\pi_n(z_-))$. Because $n\geq 2$, for every $z\in E$ we have $\pi_0(z)<\pi_{n-1}(z)\leq\pi_{n-1}(z_+)<q<\pi_n(z_-)\leq\pi_n(z)$. Hence $q\in(0,1)$, condition \eqref{eq:public-nondegeneracy} holds, and $k^*(z)=n$ for every $z\in E$. Setting $\hat{k}_2=1<n$, Theorem \ref{thm:FIE-public} implies that no full-information equivalent equilibrium exists.
\end{proof}

\subsection{Multiple signal realizations}\label{app:continuous-signals}
We now allow for continuous signals, following \citet{DugganMartinelli2001}. Because two binary ballots cannot, in general, transmit all private information with non-binary signals, we compare the double vote with an optimal single-vote cutoff equilibrium. Theorem \ref{thm:continuous-OSVE} characterizes the voting rules that replicate a single-vote cutoff equilibrium, and Corollary \ref{cor:continuous-OSVE} extends Corollary \ref{cor:unanimity} for $n\geq 3$ and interior $\hat{k}_2$.

\paragraph{Model}
Retain the model of Section \ref{sec:model}, except that $S=(\underline{s},\overline{s})\subseteq\mathbb{R}$ and, conditional on $\omega$, signals are independently and identically distributed according to a distribution function $F_\omega$ with a positive, piecewise continuous density $f_\omega$ on $S$. Let $\mathbb{P}$ denote the corresponding joint probability measure over $(\omega,s)$, and let $\mathbb{E}$ denote expectation with respect to $\mathbb{P}$. The likelihood ratio $\ell(s')\coloneqq f_G(s')/f_I(s')$ is nondecreasing on $S$. We assume that
\begin{align}
	0<\inf_{s'\in S}\ell(s')
	<\frac{q(1-\rho)}{(1-q)\rho}
	<\sup_{s'\in S}\ell(s')<\infty.
	\label{eq:continuous-nondegeneracy}
\end{align}
An equilibrium is a measurable symmetric behavioral strategy profile that is part of a perfect Bayesian equilibrium, as defined in Appendix \ref{app:equilibrium}, with regular conditional probabilities in place of conditional probability mass functions.

\paragraph{Definitions and auxiliary notation}

A strategy profile $\sigma$ \emph{implements} a measurable $f\colon S^n\to\{A,C\}$ if, for a.e.\ $s\in S^n$, we have $\mathbb{P}_\sigma(x=f(s)| s)=1$. For every $k\in N$, let $t_k\in S$ denote the cutoff in the unique symmetric responsive cutoff equilibrium under a single vote with threshold $k$ \citep[Theorem 1]{DugganMartinelli2001}. In this equilibrium, every voter $i$ votes $c$ if $s_i>t_k$ and votes $a$ if $s_i<t_k$. Let $f_k\colon S^n\to\{A,C\}$ denote the decision rule induced by this equilibrium, so that $f_k(s)=C$ if and only if $\sum_{i\in N}\mathbb{I}(s_i>t_k)\geq k$. A threshold $k\in N$ is \emph{optimal} if $\mathbb{E}[u(f_k(s),\omega)]\geq\mathbb{E}[u(f_{k'}(s),\omega)]$ for every $k'\in N$.

\begin{definition}
	An equilibrium $(\mu,\nu)$ is \emph{optimal single-vote equivalent} if there exists an optimal threshold $k\in N$ such that  $(\mu,\nu)$ implements $f_k$.
\end{definition}

For every $t\in S$, let $p_\omega(t)\coloneqq 1-F_\omega(t)$, and note that $0<p_I(t)<p_G(t)<1$. Fix $k\in N$ and, for every $i\in N$, let $M_i\coloneqq\sum_{j\neq i}\mathbb{I}(s_j>t_k)$.

\begin{remark}
	Conditional on $\omega$, $M_i$ is binomial with parameters $n-1$ and $p_\omega(t_k)$. By Bayes' rule,
	\begin{align*}
		\frac{\mathbb{P}(G |  s_i=s',M_i=m)}
		{\mathbb{P}(I |  s_i=s',M_i=m)}
		=
		\frac{\rho}{1-\rho}\ell(s')
		\left(\frac{p_G(t_k)}{p_I(t_k)}\right)^m
		\left(\frac{1-p_G(t_k)}{1-p_I(t_k)}\right)^{n-1-m}.
	\end{align*}
	In particular, $\mathbb{P}(G |  s_i=s',M_i=m)$ is nondecreasing in $s'$ and increasing in $m$. 
	%For $k\geq2$, the posterior given $s_i=s'$ and $M_i\leq k-2$ is nondecreasing in $s'$ because, conditional on the state, $M_i$ is independent of $s_i$, so the posterior odds equal $\ell(s')$ times a positive constant.
	In equilibrium, for almost every $s'\in S$,
	\begin{align}
		s'<t_k
		&\ \text{only if} \
		\mathbb{P}(G |  s_i=s',M_i=k-1)\leq q,
		\nonumber\\
		s'>t_k
		&\ \text{only if} \
		\mathbb{P}(G |  s_i=s',M_i=k-1)\geq q.
		\label{eq:continuous-pivotal}
	\end{align}
\end{remark}

\paragraph{Optimal single-vote equivalence}

\begin{theorem}\label{thm:continuous-OSVE}
	Fix $k\in N$. There exists an equilibrium implementing $f_k$ if and only if
	\begin{align}
		\hat{k}_1\geq k
		\quad\text{or}\quad
		\hat{k}_2=k,
		\label{eq:continuous-thresholds}
	\end{align}
	and the following conditions hold for almost every $s'\in S$:
	\begin{enumerate}
		\item If $\hat{k}_1=1<k$, then
		\begin{align}
			\mathbb{P}(G |  s_i=s',M_i\leq k-2)\leq q.
			\label{eq:continuous-early-adoption}
		\end{align}
		
		\item If $\hat{k}_1\geq k>1$ and $\hat{k}_2=1$, then
		\begin{align}
			\mathbb{P}(G |  s_i=s',M_i=k-2)\leq q.
			\label{eq:continuous-second-adoption}
		\end{align}
		
		\item If $\hat{k}_1>k$ and $\hat{k}_2=n$, then
		\begin{align}
			\mathbb{P}(G |  s_i=s',M_i=k)\geq q.
			\label{eq:continuous-second-rejection}
		\end{align}
	\end{enumerate}
\end{theorem}

\begin{proof}
	\emph{Necessity.}
	Suppose that a symmetric strategy profile $(\mu,\nu)$ implements $f_k$. Because signals have positive conditional densities and voters randomize independently, any product of positive-measure sets of signals and votes that occur with positive probability at those signals has positive probability.
	
	First, we show that $\mu(s')=0$ for almost every $s'<t_k$. Otherwise, with positive probability, every voter receives a signal below $t_k$ and votes $c$ in the first stage, so that $C$ is implemented although $f_k(s)=A$.
	
	Suppose that $\hat{k}_1<k$. If $\mu(s')>0$ on a positive-measure subset of $(t_k,\overline{s})$, then, with positive probability,  $\hat{k}_1$ voters receive signals above $t_k$ and vote $c$ in stage~1, and every other voter receives a signal below $t_k$. Because $\hat{k}_1<k$, this event contradicts the implementation of $f_k$. Hence, $\mu(s')=0$ for almost every $s'\in S$, and the game reaches the second stage with $K_1=0$ almost surely. Considering signal profiles in which all signals lie below $t_k$ or all signals lie above $t_k$ gives $\nu(s',a,0)=\mathbb{I}(s'>t_k)$ for almost every $s'\in S$. Hence, for almost every $s\in S^n$,
	\begin{align*}
		\mathbb{P}_{\mu,\nu}(x=C |  s)
		=
		\mathbb{I}\left(
		\sum_{i\in N}\mathbb{I}(s_i>t_k)\geq\hat{k}_2
		\right).
	\end{align*}
	Because $\sum_{i\in N}\mathbb{I}(s_i>t_k)$ takes every value in $\{0,\dots,n\}$ with positive probability, $\hat{k}_2=k$, so \eqref{eq:continuous-thresholds} holds.
	
	Next, suppose that $\hat{k}_2\neq k$. For a contradiction, suppose that there exists a positive-measure set $B\subseteq(t_k,\overline{s})$ on which $\mu(s')<1$. Because $\mu(s')=0$ for almost every $s'<t_k$, profiles with any number $m\in\{0,\dots,n\}$ of signals in $B$ and $n-m$ signals below $t_k$ occur jointly with $K_1=0$ with positive probability. Considering $m=0$ and $m=n$ gives $\nu(s',a,0)=0$ for almost every $s'<t_k$ and $\nu(s',a,0)=1$ for almost every $s'\in B$. At these profiles, conditional on $K_1=0$, policy $C$ is implemented if and only if $m\geq\hat{k}_2$, whereas $f_k(s)=C$ if and only if $m\geq k$. Because $\hat{k}_2\neq k$, no such set $B$ exists. Hence, if $\hat{k}_2\neq k$, then $\mu(s')=\mathbb{I}(s'>t_k)$ for almost every $s'\in S$ (using $\min\{k,\hat{k}_2\}$ as $m$).
	
	Suppose now that $(\mu,\nu)$ is an equilibrium. If $\hat{k}_1=1<k$, then we have that: $\hat{k}_2=k$, $\mu(s')=0$, and $\nu(s',a,0)=\mathbb{I}(s'>t_k)$ for almost every $s'\in S$ (as shown above for the case in which $\hat{k}_1<k$). For almost every $s'>t_k$, a first-stage deviation to $c$ implements $C$ immediately and changes the terminal policy from $A$ to $C$ on the positive-probability event $\{M_i\leq k-2\}$. First-stage optimality implies \eqref{eq:continuous-early-adoption} for almost every $s'>t_k$. By monotonicity of $\mathbb{P}(G |  s_i=s',M_i\leq k-2)$ in $s'$, inequality \eqref{eq:continuous-early-adoption} holds for almost every $s'\in S$.
	
	If $\hat{k}_1\geq k>1$ and $\hat{k}_2=1$, then $\hat{k}_2\neq k$, so $\mu(s')=\mathbb{I}(s'>t_k)$ for almost every $s'\in S$. Consider a voter with $s'>t_k$ at the second-stage history $(s',c,k-1)$. At this history, $M_i=k-2$ almost surely, and the equilibrium implements $A$. Because $\hat{k}_2=1$, the voter implements $C$ by voting $c$. Second-stage optimality implies \eqref{eq:continuous-second-adoption} for almost every $s'>t_k$, and monotonicity in $s'$ implies \eqref{eq:continuous-second-adoption} for almost every $s'\in S$.
	
	If $\hat{k}_1>k$ and $\hat{k}_2=n$, then $k<n=\hat{k}_2$, so $\hat{k}_2\neq k$ and $\mu(s')=\mathbb{I}(s'>t_k)$ for almost every $s'\in S$. Consider a voter with $s'<t_k$ at the second-stage history $(s',a,k)$. At this history, $M_i=k$ almost surely, and the equilibrium implements $C$. Because $\hat{k}_2=n$, the voter implements $A$ by voting $a$. Second-stage optimality implies \eqref{eq:continuous-second-rejection} for almost every $s'<t_k$, and monotonicity in $s'$ implies \eqref{eq:continuous-second-rejection} for almost every $s'\in S$.
	
	\medskip
	\noindent
	\emph{Sufficiency.}
	Because $S=(\underline{s},\overline{s})$ is open and $\mathbb{P}(G |  s_i=s',M_i=m)$ is nondecreasing in $s'$, condition \eqref{eq:continuous-pivotal} holds for every $s'<t_k$ and every $s'>t_k$; additionally, each of \eqref{eq:continuous-early-adoption}--\eqref{eq:continuous-second-rejection} holds for every $s'\in S$ if it holds for almost every $s'\in S$. Define $\tau\colon S\to\{0,1\}$ by $\tau(s')=\mathbb{I}(s'>t_k)$ for $s'\neq t_k$ and $\tau(t_k)=\mathbb{I}(\mathbb{P}(G |  s_i=t_k,M_i=k-1)>q)$. Then $\tau(s')=1$ implies $\mathbb{P}(G |  s_i=s',M_i=k-1)\geq q$, and $\tau(s')=0$ implies $\mathbb{P}(G |  s_i=s',M_i=k-1)\leq q$, for every $s'\in S$.
	
	Suppose first that $\hat{k}_1<k$ and $\hat{k}_2=k$. Let $\mu(s')=0$ and $\nu(s',v,m)=\tau(s')$ for every $(s',v,m)\in H$. At every second-stage history $(s',v,m)\in H$, let beliefs about $(\omega,s_{-i})$ be given by the conditional distribution of $(\omega,s_{-i})$ given $s_i=s'$, and let beliefs about $v_{-i,1}$ assign probability one to a profile consistent with $K_1=m$, independently of $(\omega,s_{-i})$. These beliefs satisfy Bayesian consistency. Because $\tau(s_j)=\mathbb{I}(s_j>t_k)$ almost surely, the profile implements $f_k$, and second-stage optimality holds for every $s'\in S$ by the choice of $\tau$.
	
	If $\hat{k}_1\geq 2$, then a unilateral first-stage deviation cannot implement $C$ in stage~1 and does not affect other voters' continuation strategies, so first-stage optimality follows from second-stage optimality. If $\hat{k}_1=1$, then a first-stage deviation to $c$ implements $C$ immediately. If $\tau(s')=0$, then this deviation changes the terminal policy only on the event $\{M_i\leq k-1\}$, on which the voter weakly prefers $A$ by $\mathbb{P}(G |  s_i=s',M_i=k-1)\leq q$ and monotonicity in $M_i$. If $\tau(s')=1$, then this deviation changes the terminal policy only on the event $\{M_i\leq k-2\}$; conditional on this event and $s_i=s'$ the expected payoff from $A$ is at least that from $C$ by \eqref{eq:continuous-early-adoption}. Hence, first-stage optimality holds for every $s'\in S$.

	Suppose next that $\hat{k}_1\geq k$. Let $\mu(s')=\tau(s')$ for every $s'\in S$, and let $\nu(s',v,m)=\mathbb{I}(m\geq k)$ at every second-stage history $(s',v,m)\in H$ satisfying $\mathbb{I}(v=c)=\tau(s')$. At every second-stage history $(s',v,m)\in H$, let voter $i$'s beliefs be given by the conditional distribution of $(\omega,s_{-i},v_{-i,1})$ given $s_i=s'$ and $M_i=m-\mathbb{I}(v=c)$, assuming that every other voter follows $\mu$. These beliefs are well defined because $0\leq m-\mathbb{I}(v=c)\leq n-1$, and they satisfy Bayesian consistency. At histories with $\mathbb{I}(v=c)\neq\tau(s')$, let $\nu$ be a continuation best response, resolving indifference in favor of $a$. Specifically, if $\mathbb{I}(v=c)=\tau(s')$, then we have $\nu(s',v,m)=\mathbb{I}(m\geq k)$, and, otherwise, we have
	\begin{align*}
		\nu(s',v,m)
		=
		\begin{cases}
			\mathbb{I}\big(\mathbb{P}(G\mid s_i=s',M_i=m-\mathbb{I}(v=c))>q\big)
			& \text{if }(m<k,\ \hat{k}_2=1)\text{ or }(m\geq k,\ \hat{k}_2=n),\\
			0 & \text{otherwise,}
		\end{cases}
	\end{align*}
	which is measurable and specifies a continuation best response at every history with $\mathbb{I}(v=c)\neq\tau(s')$.	Because $\tau(s_j)=\mathbb{I}(s_j>t_k)$ almost surely, this profile implements $f_k$.

	To verify optimality, fix $i\in N$ and condition on $(s_i,{M}_i)$ (under the other voters' prescribed strategies, $M_i$ is their number of first-stage $c$-votes almost surely). If ${M}_i=k-1$, then the equilibrium implements $C$ if $\tau(s_i)=1$ and $A$ if $\tau(s_i)=0$, maximizing voter $i$'s expected utility conditional on $(s_i,{M}_i)$ by the choice of $\tau$. If ${M}_i\leq k-2$, then, for either first-stage vote of voter $i$, the game reaches stage~2 with $K_1<k$ and every other voter votes $a$. If $\hat{k}_2\geq 2$, then voter $i$ cannot change the terminal policy; if $\hat{k}_2=1$, then voter $i$ weakly prefers $A$ conditional on $(s_i,{M}_i)$ by \eqref{eq:continuous-second-adoption} and monotonicity of the posterior in $M_i$. By a similar argument, if ${M}_i\geq k$, then either $C$ is implemented in stage~1 or every other voter votes $c$ in stage~2, and if $\hat{k}_1>k$ and $\hat{k}_2=n$, voter $i$ weakly prefers $C$ conditional on $(s_i,{M}_i)$ by \eqref{eq:continuous-second-rejection} and monotonicity in $M_i$. In every case, conditional on $(s_i,{M}_i)$, no deviation increases voter $i$'s expected utility. Therefore, first-stage optimality holds. Moreover, because at every history $(s',v,m)\in H$ with $\mathbb{I}(v=c)=\tau(s')$ voter $i$'s belief concentrates on ${M}_i=m-\tau(s')$, second-stage optimality holds.
\end{proof}

\begin{remark}
	If $\hat{k}_1\geq 2$ and $2\leq\hat{k}_2\leq n-1$, then conditions 1--3 in Theorem \ref{thm:continuous-OSVE} hold vacuously, so an equilibrium implementing $f_k$ exists if and only if \eqref{eq:continuous-thresholds} holds.
\end{remark}

\begin{corollary}\label{cor:continuous-OSVE}
	Suppose that $n\geq 3$. An optimal single-vote equivalent equilibrium exists for every admissible value of the parameters in $(\rho, F_G, F_I, q)$, and every $\hat{k}_2\in\{2, \dots, n-1\}$, if and only if $\hat{k}_1=n$.
\end{corollary}

\begin{proof}
	Fix $n\geq 3$. Suppose that $\hat{k}_1=n$. For any admissible $(\rho,F_G,F_I,q)$ and any $\hat{k}_2\in\{2,\dots,n-1\}$, let $k\in N$ be an optimal single-vote threshold. Because $\hat{k}_1=n\geq k$, $\hat{k}_1\geq 3>1$, and $2\leq\hat{k}_2\leq n-1$, Theorem \ref{thm:continuous-OSVE} gives an equilibrium implementing $f_k$.
	
	Conversely, suppose that $\hat{k}_1<n$. Set $\hat{k}_2=2\in\{2,\dots,n-1\}$, $\rho=q=1/2$, and $S=(0,1)$. Let $f_I=1$ on $S$, and let $f_G$ equal $a=2^{-n}$ on $(0,1/2]$ and $b=2-a$ on $(1/2,1)$. Because $(a+b)/2=1$ and $0<a<1<b<2$, $f_G$ is a positive piecewise continuous density and \eqref{eq:continuous-nondegeneracy} holds.
	
	Let $m(s)=\sum_{j\in N}\mathbb{I}(s_j>1/2)$. By Bayes' rule, the posterior odds given $s$ are $a^{n-m(s)}b^{m(s)}$. If $m(s)<n$, then these odds are at most $ab^{n-1}<1$. If $m(s)=n$, then these odds equal $b^n>1$. Hence, $A$ is strictly optimal if $m(s)<n$, and $C$ is strictly optimal if $m(s)=n$.
	
	Under the single-vote threshold $n$, if every other voter uses cutoff $1/2$, then voter $i$ is pivotal if and only if $\min_{j\neq i}s_j>1/2$. Conditional on this event and $s_i$, the posterior odds are $ab^{n-1}<1$ if $s_i\leq 1/2$ and $b^n>1$ if $s_i>1/2$. Hence $1/2$ is a symmetric responsive equilibrium cutoff. By uniqueness, $t_n=1/2$, so $f_n(s)$ is strictly optimal at every $s\in S^n$.
	
	Fix any $k<n$. If $t_k\leq 1/2$, then $f_k(s)=C$ and $f_n(s)=A$ for every $s\in S^n$ with $m(s)=n-1$. If $t_k>1/2$, then $f_k(s)=A$ and $f_n(s)=C$ for every $s\in(1/2,t_k)^n$. In either case, $\mathbb{P}(f_k(s)\neq f_n(s))>0$. Therefore, $\mathbb{E}[u(f_k(s),\omega)]<\mathbb{E}[u(f_n(s),\omega)]$, so $n$ is the unique optimal single-vote threshold.
	
	By Theorem \ref{thm:continuous-OSVE}, an equilibrium implementing $f_n$ requires $\hat{k}_1\geq n$ or $\hat{k}_2=n$. Because $\hat{k}_1<n$ and $\hat{k}_2=2<n$, no optimal single-vote equivalent equilibrium exists.
\end{proof}
	
	\newpage
	\bibliographystyle{te}
	\phantomsection
	\addcontentsline{toc}{section}{\refname}
	\bibliography{DoubleVotes}
	
\end{document}